\documentclass{aastex701}

\usepackage{amsmath}
\usepackage{graphicx}
\usepackage{subcaption} 
\usepackage{threeparttable}
\usepackage{multirow}
\usepackage{booktabs}

\begin{document}

\title{Geometric Determination of Both Component Masses and Orbital Elements in PSR B1259-63/LS 2883}

\author[]{Yingjie Li}
\affiliation{Purple Mountain Observatory, Chinese Academy of Sciences, Nanjing 210008,People's Republic of China;}
\affiliation{University of Science and Technology of China, Jinzhai Road, Hefei 230026, People's Republic of China;}
\email[]{}

\author[]{Xianjin Shen}
\affiliation{Purple Mountain Observatory, Chinese Academy of Sciences, Nanjing 210008,People's Republic of China;}
\affiliation{University of Science and Technology of China, Jinzhai Road, Hefei 230026, People's Republic of China;}
\email[]{}

\author[]{Zehao Lin}
\affiliation{Purple Mountain Observatory, Chinese Academy of Sciences, Nanjing 210008,People's Republic of China;}
\email[]{}

\author[]{Dejian Liu}
\affiliation{College of Mathematics and Physics, China Three Gorges University, Yichang 443000, People's Republic of China;}
\affiliation{Center for Astronomy and Space Sciences, China Three Gorges University, Yichang 443000, People's Republic of China;}
\email[]{}

\author[]{Kangteng Chang}
\affiliation{College of Mathematics and Physics, China Three Gorges University, Yichang 443000, People's Republic of China;}
\affiliation{Center for Astronomy and Space Sciences, China Three Gorges University, Yichang 443000, People's Republic of China;}
\email[]{}

\author[]{Jingjing Li}
\affiliation{Purple Mountain Observatory, Chinese Academy of Sciences, Nanjing 210008,People's Republic of China;}
\affiliation{University of Science and Technology of China, Jinzhai Road, Hefei 230026, People's Republic of China;}
\email[]{}

\author[]{Yao Huang}
\affiliation{College of Mathematics and Physics, China Three Gorges University, Yichang 443000, People's Republic of China;}
\affiliation{Center for Astronomy and Space Sciences, China Three Gorges University, Yichang 443000, People's Republic of China;}
\email[]{}



\author[]{Xiuhui Chen}
\affiliation{College of Mathematics and Physics, Hunan University of Arts and Science, Changde 415000, People's Republic of China}
\email[]{}

\author[]{Ye Xu}
\altaffiliation{Corresponding Author}
\affiliation{Purple Mountain Observatory, Chinese Academy of Sciences, Nanjing 210008,People's Republic of China;}
\affiliation{University of Science and Technology of China, Jinzhai Road, Hefei 230026, People's Republic of China;}
\affiliation{Xinjiang Astronomical Observatory, Chinese Academy of Sciences, Urumqi, Xinjiang, 830011, People's Republic of China}
\email[show]{xuye@pmo.ac.cn}

\begin{abstract}
PSR B1259-63/LS 2883, a pulsar-massive star binary, is one of the most extensively studied gamma-ray binaries. The masses of the binary components and their orbital elements are essential for understanding particle acceleration, emission, and absorption processes in gamma-ray binaries. By combining radio Very Long Baseline Interferometry (VLBI) measurements of the pulsar's orbital motion with the astrometric orbit of the massive companion revealed by Gaia data release 4 (DR4) astrometric data, we present the first purely geometric and dynamical determination of the individual component masses and the complete set of orbital elements for this system, based solely on Keplerian dynamics. We obtain a pulsar mass of $2.01_{-0.36}^{+0.42}$ $M_\odot$ and a companion mass of $19.79_{-3.35}^{+3.53}$ $M_\odot$. This work demonstrates the feasibility of determining the masses and orbital elements of compact binaries in a model-independent manner from joint optical and radio astrometric measurements, without invoking higher-order dynamical effects. Our approach provides a promising framework for accurate determinations of compact binary masses and orbital elements by combining radio VLBI with optical astrometry.
\end{abstract}

\keywords{\uat{Pulsars}{1306} --- \uat{Binary pulsars}{153} --- \uat{Astrometry}{80} --- \uat{Orbital elements}{1177} --- \uat{Keplerian orbit}{884} --- \uat{Orbit determination}{1175}}


\section{Introduction} \label{sect:intro}

Gamma-ray binaries are binary systems consisting of a massive star and a compact object, in which the peak of the nonthermal emission lies in the gamma-ray band. To date, only nine gamma-ray binaries have been identified \citep{Dubus2013, van-Soelen+2024}. The component masses are among the most fundamental parameters governing the physics of these systems. The mass of the compact object determines whether it is a neutron star or a black hole, with fundamentally different implications for the underlying emission mechanisms, namely, pulsar-wind shocks or accretion-powered jets, respectively \citep{Tavani+1997}. The mass of the companion star, through its stellar-wind momentum flux and luminosity, sets the characteristic shock location and the target soft-photon field, thereby influencing the location of the spectral energy distribution (SED) peak \citep{Bosch-Ramon+2006}. Furthermore, the mass ratio and orbital configuration determine the periastron separation and play a key role in shaping TeV flaring activity \citep{Chernyakova+2009}. Crucially, only when the component masses and orbital elements (e.g., orbital period, eccentricity, and inclination) are simultaneously and accurately determined can the periastron separation, wind-collision geometry, and characteristic size of the emission region be robustly constrained. This enables the mass-shock-SED connection to be translated from a qualitative picture into quantitative, testable predictions \citep{Dubus2013}, which are essential for identifying the nature of the compact object and establishing the physical processes responsible for the observed high-energy emission \citep{Dubus2006}.

Measuring the masses of compact objects has long been a challenging task. The principal approaches to dynamical mass measurements in compact binaries include: (1) combining the light curves and radial-velocity measurements of eclipsing binaries, which is applicable to systems with nearly edge-on orbital inclinations \citep{Jayasinghe+2021}; (2) astrometric monitoring of binary orbital motion, which measures the orbital wobble of the components on the plane of the sky; and (3) combining radial-velocity curves with other observational techniques. Pulsar timing has also been widely used to measure neutron star masses \citep[e.g.,][]{Kramer+2006}. Gravitational-wave observations \citep{Abbott+2023} primarily probe merging compact binary systems and are therefore not directly applicable to gamma-ray binaries. Spectral analyses of thermonuclear X-ray bursts \citep[applicable only to neutron star X-ray binaries;][]{Ozel-Freire2016} and other indirect methods based on radiative properties, such as quasi-periodic oscillations \citep{van-der-Klis2006, Molla+2017}, can also provide compact object mass estimates. These indirect approaches, however, are more strongly dependent on assumptions about the underlying emission physics and may therefore introduce additional systematic uncertainties compared with direct dynamical measurements. \citet{Fan+2024} compiled mass measurements for 123 neutron stars, reporting a maximum mass of $2.35 \pm 0.17,M_{\odot}$, whereas the maximum mass obtained from dynamical measurements is $2.12 \pm 0.16,M_{\odot}$. Notably, none of these studies has directly monitored the orbital motions of both components and simultaneously determined their masses and orbital elements from their combined orbital information.

Astrometric monitoring of binary orbital motion is considered one of the most direct and relatively model-independent approaches to determining binary masses and orbital elements. At radio wavelengths, very long baseline interferometry (VLBI) astrometry has so far been used to monitor the orbital motion of compact objects in two binary systems, PSR B1259-63/LS 2883 and Cygnus X-1 \citep{Miller-Jones+2018, Miller-Jones+2021}. In recent years, Gaia optical astrometry has opened up an important avenue for studying compact binaries. By accurately tracking the orbital motion of the optically visible component and combining the astrometric measurements with its mass inferred from spectroscopic and photometric analyses, the mass and orbital elements of the unseen compact companion can be determined \citep[e.g.,][]{GaiaBH1+2023, GaiaBH2+2023, GaiaNS1+2024, GaiaNSothers+2024, GaiaBH3+2024, GaiaNS2026, GaiaDR4BH, Li+2026ApJ, Liu+2026}. It is worth noting that the mass estimates of the visible stars themselves rely on stellar atmosphere and evolutionary models. Combining VLBI and Gaia astrometry offers the possibility of simultaneously determining the individual masses of both binary components through a purely geometric and Keplerian dynamical approach.

PSR B1259-63/LS 2883 is a key system for understanding the physics of gamma-ray binaries \citep{Miller-Jones+2018}. They provided a detailed account of the efforts to constrain fundamental system parameters, including its orbital inclination and distance. By combining VLBI observations (specifically, those conducted with the Australian Long Baseline Array, LBA) and pulsar timing measurements \citep{Shannon+2014}, \citet{Miller-Jones+2018} determined the reference position of the binary (J2000 equatorial coordinates, $\alpha_0$ and $\delta_0)$, parallax, $\varpi$, proper motions, $\mu_{\alpha^{\ast}}$ and $\mu_\delta$, and orbital elements of the pulsar PSR B1259-63, including the inclination, $i$, longitude of the ascending node, $\Omega$, orbital period, $P$, time of periastron passage, $T_p$, eccentricity, $e$, projected semimajor axis, $a_{\rm radio}\sin i$, and argument of periastron, $\omega_{\rm radio}$. However, the individual masses of the two components were not determined in that study. The astrometric orbit of LS 2883 itself, particularly its angular semimajor axis and orbital motion on the plane of the sky, had not yet been directly measured.

With the availability of multi-epoch astrometric data from Gaia data release 4 (DR4), combining these measurements with the multi-epoch radio astrometric positions reported by \citet{Miller-Jones+2018} enables us, for the first time, to simultaneously determine the orbital elements of both the optically visible companion (LS 2883, Gaia DR4 source ID: 5862299960127967488) and the pulsar PSR B1259-63, as well as the individual masses of the two components. This is the primary objective of this work.

\section{Data and Method} \label{sec:data-method}

\subsection{Data}\label{sec:data}

Our analysis is based on two complementary data sets: radio astrometric measurements tracing the orbital motion of the pulsar PSR B1259-63 \citep{Miller-Jones+2018}, and multi-epoch astrometric data from Gaia DR4 tracing the orbital motion of LS 2883 \citep{GaiaDR4Content, GaiaDR4Astrometry}.

The Gaia multi-epoch astrometric data include the transit and CCD identifiers, observation times (in TCB), along-scan (AL) positions and their errors, the AL parallax factors at each epoch, scan position angles, and the AGIS per-CCD quality flags \citep{GaiaDR4Astrometry}. We retain only measurements flagged as usable by AGIS, resulting in a final sample of 798 AL measurements.

The radio astrometric data comprise 11 epochs, each providing a two-dimensional absolute position of the pulsar. These observations span MJD 56368.62-57977.21, corresponding to approximately 4.40 yr, with intervals of 61-295 days between consecutive epochs (a median interval of approximately 152 days). The Gaia observations span MJD 56976.25-58852.57, corresponding to approximately 5.14 yr. We adopt TCB as the time standard for all data used in this work.

\subsection{Method}\label{sec:method}

In a binary system, the two components orbit their common center of mass, and their relative orbit is described by six Keplerian orbital elements. If the orbital motions of both the optically visible companion and the radio source can be astrometrically tracked, their orbits must be described by the same set of orbital parameters, with the exception that their semimajor axes scale according to the inverse mass ratio and their arguments of periastron  differ. Accordingly, we divide the model parameters into two categories. The five orbital elements ($P$, $e$, $i$, $\Omega$, and $T_p$), together with the parallax and proper motions ($\varpi$, $\mu_{\alpha^{\ast}}$, and $\mu_\delta$), are shared by the two components, whereas the semimajor axes ($a_{\rm Gaia}$ and $a_{\rm radio}$)  and arguments of periastron ($\omega_{\rm Gaia}$ and $\omega_{\rm radio}$) are component-specific.
Here, the subscripts Gaia and radio refer to the astrometric orbits of LS 2883 and PSR B1259-63, respectively.

We jointly use the one-dimensional (1D) Gaia AL measurements at the individual CCD level and the two-dimensional absolute radio astrometric positions, expressed as offsets relative to the binary barycenter, to constrain the common orbital solution. At each epoch, we first solve Kepler's equation for the eccentric anomaly, $E$, and then use the Thiele-Innes constants to project the orbital ellipse onto the plane of the sky, yielding the positional offsets $\Delta\alpha^{\ast}$ and $\Delta\delta$. These two-dimensional offsets can be directly compared with the radio astrometric measurements, whereas each Gaia AL measurement corresponds to the projection of the same two-dimensional displacement onto the scan direction. 

To account for additional scatter in each data channel, we introduce a jitter term ($j_c$) for each channel, such that the effective variance is given by $\sigma_i^2+j_c^2$. The likelihood function is then constructed as 
\begin{equation}
  -\ln L = \frac{1}{2}\sum_{c}\sum_{i\in c}
  \left[
    \frac{r_{i}^{2}}{\sigma_{i}^{2} + j_{c}^{2}}
    + \ln\!\left( 2\pi\left(\sigma_{i}^{2} + j_{c}^{2}\right) \right)
  \right],
  \label{eq:like}
\end{equation}
where $r_i$ denotes the model residual, and the summation is performed over all data channels, including the Gaia AL measurements and the two coordinate components of the radio astrometry.

We adopt Gaussian priors on the orbital period $P$ and eccentricity $e$, based on the pulsar timing measurements, with standard deviations of 0.01 in $\log P$ and 0.02 in $e$, respectively. Uniform priors are adopted for all remaining parameters. We perform MCMC sampling and estimate the posterior distributions of the model parameters using the \texttt{emcee} package \citep{Foreman-Mackey+2013}.

The individual masses of the two binary components can then be derived from their respective orbital semimajor axes, together with $P$, using Keplerian dynamics 
\begin{equation}
  \frac{a_{\rm Gaia}}{a_{\rm radio}} = \frac{M_{\rm radio}}{M_{\rm Gaia}}, \quad \quad M_{\rm radio} + M_{\rm Gaia} = \frac{\left(a_{\rm Gaia} + a_{\rm radio}\right)^3}{P^2},
  \label{eq:twobody}
\end{equation}
with the masses, the semimajor axes and $P$ in unites of $M_{\odot}$, au, and years, respectively. As a geometric and dynamical approach that does not rely on stellar evolutionary models or higher-order dynamical corrections, this method substantially reduces the uncertainties associated with additional model assumptions. 

\section{Results and Discussion}\label{sec:result-discussion}

\begin{figure}[htbp]
    \centering
        \includegraphics[width=0.9\linewidth]{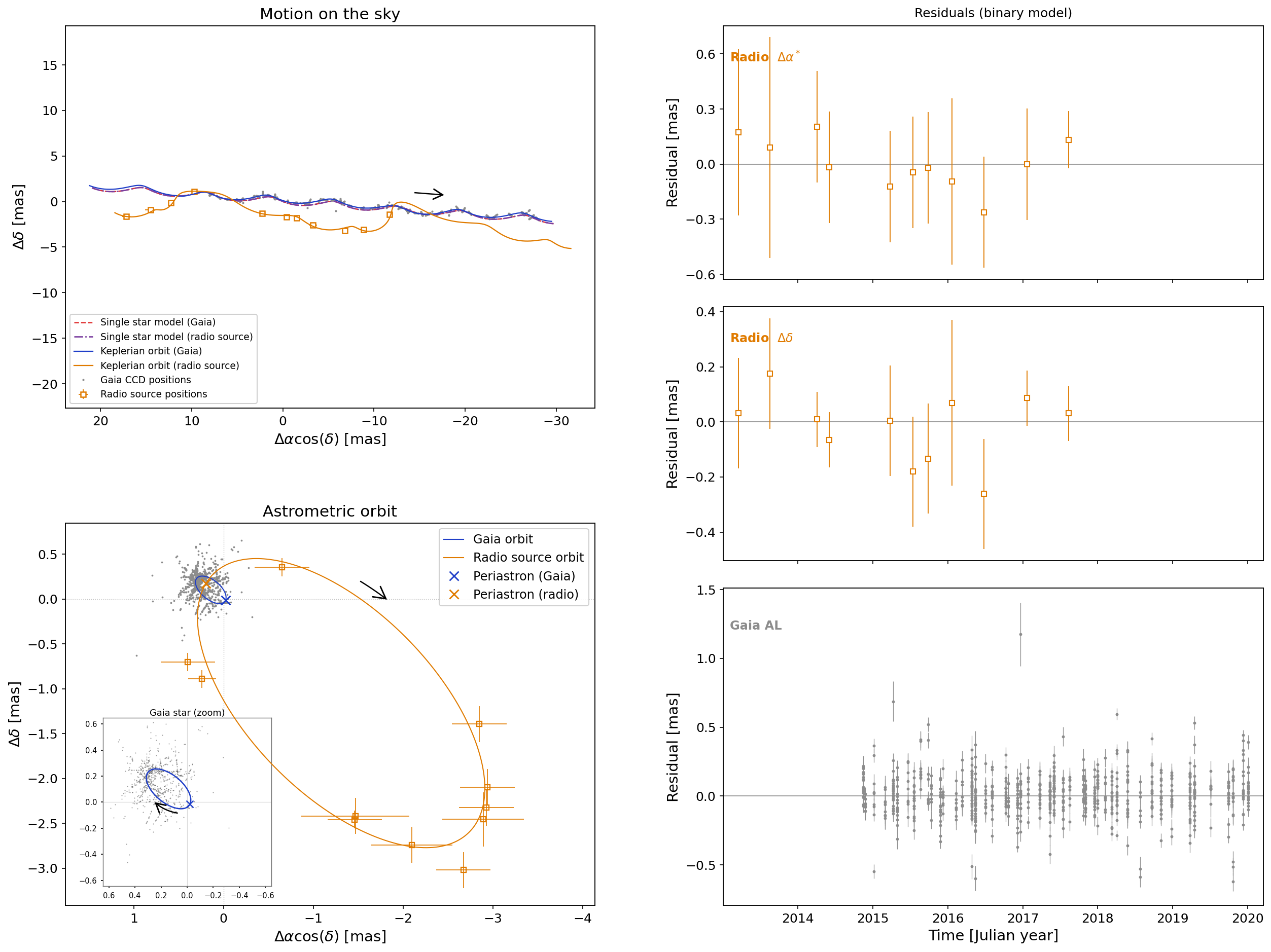}
    \caption{Astrometric data and orbital solution for PSR B1259-63/LS 2883. Top-left: Sky-plane motion of the Gaia photocenter (LS 2883) and the radio source (PSR B1259-63). Bottom-left: Astrometric orbits of the Gaia and radio sources after subtracting the parallax and proper-motion contributions, compared with the corresponding astrometric measurements. Top-middle and top-right: Residuals of the radio astrometric measurements in R.A. and Dec. directions, respectively. Bottom-right: Residuals of the Gaia AL astrometric measurements.\label{fig:orbit}}
\end{figure}

\begin{figure}[htbp]
    \centering
        \includegraphics[width=1.05\linewidth]{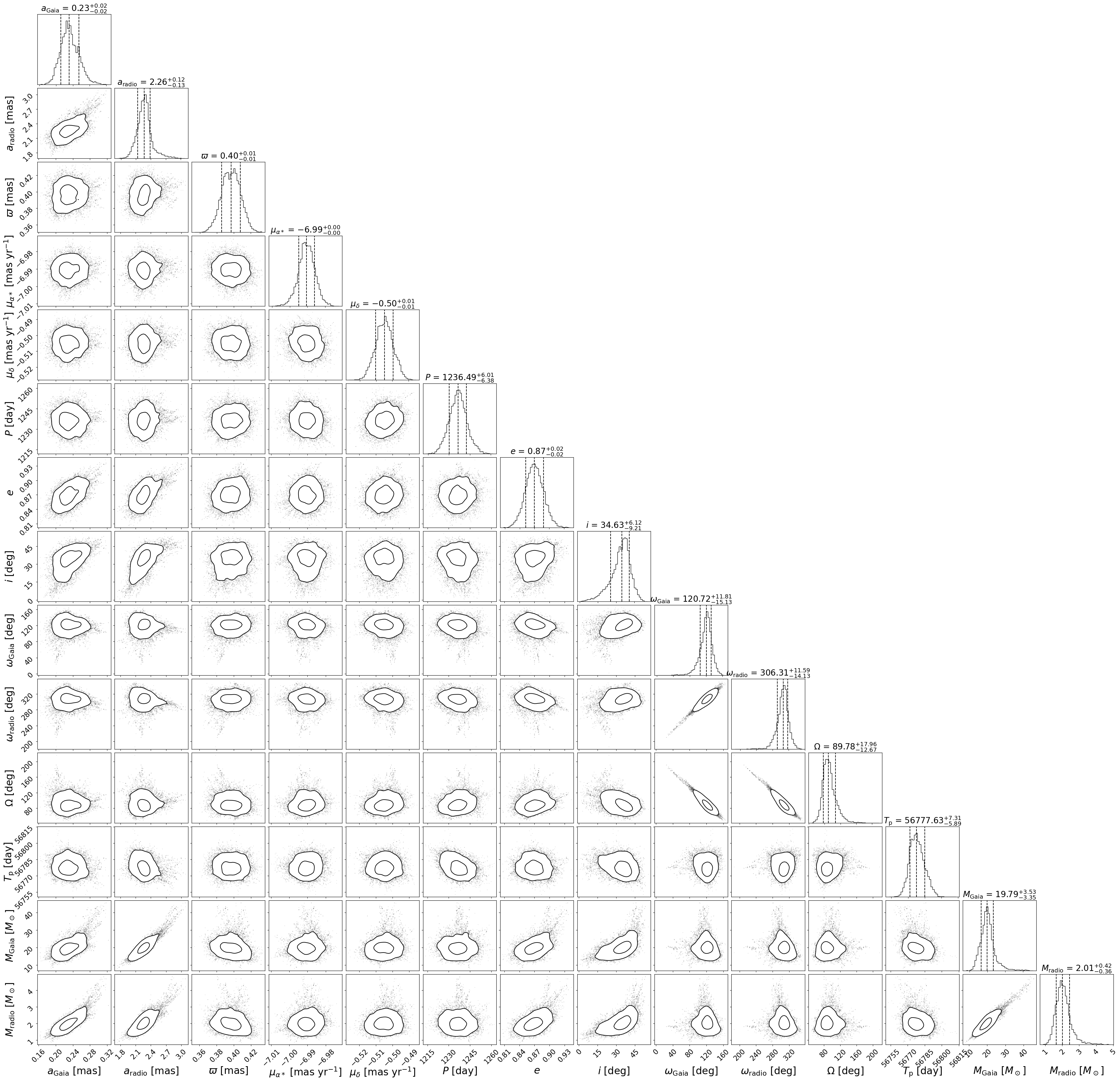}   
    \caption{Posterior distributions of the fitted model parameters and derived physical parameters.\label{fig:corner}}
\end{figure}

\begin{table}[htbp]
    \tiny
    \setlength\tabcolsep{2.5pt}
    \caption{Results of the joint Gaia and radio astrometric fit\label{table:result}}
    \centering
    \begin{tabular}{llccc}
    \toprule
    Parameter & unit & Symbol & Value (this work) & Value \citep{Miller-Jones+2018} \\ 
    \midrule
    \multicolumn{5}{c}{Astrometric parameters} \\
    \midrule
    Reference position in R.A. (J2000) & deg & $\alpha_0$ & $195.6984886 \pm 0.0000001$ & $195.69849\pm0.00018$ \\
    Reference position in Dec. (J2000) & deg & $\delta_0$ & $-63.83573036 \pm 0.00000003$ & $-63.83573\pm0.00008$ \\
    Proper motion in R.A. & mas yr$^{-1}$ & $\mu_{\alpha^{\ast}}$ & $-6.991^{+0.005}_{-0.004}$ & $-7.01 \pm 0.03$ \\
    Proper motion in Dec. & mas yr$^{-1}$ & $\mu_{\delta}$ & $-0.505\pm0.005$ & $-0.53 \pm 0.03$ \\
    Parallax & mas & $\varpi$ & $0.40\pm0.01$ & $0.38 \pm 0.05$ \\
    \midrule
    \multicolumn{5}{c}{Orbital elements} \\
    \midrule
    Orbital period & days & $P$ & $1236.49_{-6.38}^{+6.01}$ & $1236.724526 \pm 0.000006^a$ \\
    Eccentricity & ... & $e$ & $0.87 \pm 0.02$ & $0.86987970 \pm 0.00000006^a$ \\
    Inclination angle & deg & $i$ & $34.63_{-9.21}^{+6.12}$ & $26 \pm 3$ \\
    Argument of periastron of Radio source (PSR B1259-63) & deg & $\omega_{\rm radio}$ & $306.31_{-14.13}^{+11.59}$ & $138.665013 \pm 0.000011^a$ \\
    Argument of periastron of Gaia source (LS 2883) & deg & $\omega_{\rm Gaia}$ & $120.72_{-15.13}^{+11.81}$ & ... \\ 
    Longitude of the ascending node & deg & $\Omega$ & $89.78_{-12.67}^{+17.96}$ & $189 \pm 2$ \\
    Epoch of periastron & MJD & $T_p$ & $56777.63_{-5.89}^{+7.31}$ & $56781.418307 \pm 0.0000007^{a,b}$ \\
    $\omega_{\rm radio} + \Omega$ & deg & $\omega_{\rm radio} + \Omega$ & $396.09_{-18.11}^{+17.97}$ & $327.67 \pm 2$ \\
    Semi-major axis semi-major axis of Radio source (PSR B1259-63) & mas & $a_{\rm radio}$ & $2.26_{-0.13}^{+0.12}$ & ... \\
    Semi-major axis semi-major axis of Gaia source (LS 2883) & mas & $a_{\rm Gaia}$ & $0.23_{-0.02}^{+0.02}$ & ... \\
    Semimajor axes of the full orbit & mas & $a_{\rm mas}$ & $2.49\pm0.14$ & ...\\
    Semi-major axis semi-major axis of Radio source (PSR B1259-63) & au & $a_{\rm radio,au}$ & $5.71_{-0.34}^{+0.33}$ & ... \\
    Semi-major axis semi-major axis of Gaia source (LS 2883) & au & $a_{\rm Gaia,au}$ & $0.58_{-0.05}^{+0.06}$ & ... \\ 
    Semimajor axes of the full orbit & au & $a_{\rm au}$ & $6.30_{-0.38}^{+0.35}$ & ...\\
    Projected semi-major axis of Radio source (PSR B1259-63) & au & $a_{\rm radio,au}\sin i$ & $3.25_{-0.78}^{+0.54}$ & $2.598034 \pm 0.00000028^a$ \\
    \midrule
    \multicolumn{5}{c}{Dynamical masses} \\
    \midrule    
    Mass of Radio source (PSR B1259-63) & $M_{\odot}$ & $M_{\rm radio}$ & $2.01_{-0.36}^{+0.42}$ & ...\\
    Mass of Gaia source (LS 2883) & $M_{\odot}$ & $M_{\rm Gaia}$ & $19.79_{-3.35}^{+3.53}$ & ...\\
    \midrule
    \multicolumn{5}{c}{Goodness-of-Fit Assessment} \\
    \midrule       
    Reduced $\chi^2$ & ... & $\chi^2$ & 1.007 & 0.54 \\
    Jitter of Radio source (PSR B1259-63) & mas & $j_{\rm radio}$ & $0.030_{-0.022}^{+0.059}$ & ... \\
    Jitter of Gaia source (LS 2883) & mas & $j_{\rm Gaia}$ &$0.132_{-0.005}^{+0.004}$ & ... \\
    \bottomrule
    \end{tabular}
    \begin{tablenotes}
        \item[a] The corresponding values are adopted from pulsar timing measurements 
        \citep{Shannon+2014}.
        \item[b] The reference time of periastron passage is shifted by three orbital periods to the observational time span: 53071.2447290 + $1236.724526\times3$.
     \end{tablenotes}
\end{table}

The fitting results for PSR B1259-63/LS 2883 are presented in Table~\ref{table:result} and Figures~\ref{fig:orbit}--\ref{fig:corner}. The reduced $\chi^2 = 1.007$, indicating an excellent overall agreement between the model and the data, with the residual scatter being consistent with the adopted measurement uncertainties and jitter terms.

As shown in Table~\ref{table:result}, our measurements of the reference coordinates, parallax, and proper motions are consistent with those reported by \citet{Miller-Jones+2018} within 1$\sigma$. Compared with their results, our measurements improve the precision of the proper motions by approximately an order of magnitude and that of the parallax by a factor of about five.

The key orbital parameters that characterize the binary orbit include the eccentricity $e$, inclination $i$, and semimajor axes of the two components. Our measurements of $e$ and $i$ are consistent with those reported by \citet{Miller-Jones+2018} within $1\sigma$. To compare the semimajor axes, we calculate the projected semimajor axis of the radio source, which is also consistent with their result within $1\sigma$. In addition, the time of periastron passage $T_p$ agrees with their measurement within $1\sigma$. Overall, our measurements of $P$, $e$, and $i$ are consistent with those reported by \citet{Miller-Jones+2018}, while some differences remain in the orbital orientation parameters.

The difference between the two arguments of periastron, $\omega_{\rm radio}-\omega_{\rm Gaia}$, is consistent with the theoretically expected value of $180^\circ$ within $1\sigma$. The individual values of $\omega_{\rm radio}$ and $\Omega$, however, show noticeable differences from those reported by \citet{Miller-Jones+2018}. These angular parameters, together with $\omega_{\rm Gaia}$, are correlated in our posterior distributions, indicating covariances among the orbital orientation parameters. In particular, the combination $\omega_{\rm radio}+\Omega$ differs from the value implied by their joint VLBI-timing solution at the $\sim$3.8$\sigma$ level. Nevertheless, the orbital trajectory shown in Figure~\ref{fig:orbit} closely overlaps with that presented in figure 6 of \citet{Miller-Jones+2018}, indicating that the two solutions yield very similar projected orbital geometries despite the differences in the individual orbital orientation parameters. The discrepancy in the angular parameters may be associated with systematic effects arising from differences in the data sets and fitting strategies. Beyond these parameters, our analysis provides a more complete determination of the orbital elements, particularly those of LS 2883 (see Table~\ref{table:result}).


A key result of this work is the simultaneous determination of the individual masses of PSR B1259-63 and LS 2883 through a purely geometric and Keplerian dynamical approach, yielding $2.01_{-0.36}^{+0.42}$ $M_{\odot}$ and $19.79_{-3.35}^{+3.53}$ $M_{\odot}$, respectively. This provides the first dynamical mass measurement of PSR B1259-63. For LS 2883, \citet{Negueruela+2011} estimated a mass of $26.6^{+23.5}_{-10.5}$ $M_{\odot}$ by accounting for the deprojection of the stellar rotational velocity, assuming a rotation-axis inclination of $35^\circ$. Our dynamical mass estimate falls within their reported range and provides an independent constraint on the mass of LS 2883.

\section{SUMMARY}

By combining VLBI astrometric monitoring of the pulsar's orbital motion with the orbital motion of the massive companion revealed by Gaia DR4 astrometry, we have, for the first time, determined the individual masses and complete orbital elements of both components in the gamma-ray binary PSR B1259-63/LS 2883 through a purely geometric and Keplerian dynamical approach. This yields a mass of $2.01_{-0.36}^{+0.42}$ $M_\odot$ for PSR B1259-63 and $19.79_{-3.35}^{+3.53}$ $M_\odot$ for LS 2883. More broadly, this is the first determination of the individual masses and complete orbital elements of both components in a compact binary system (including gamma-ray binaries) using this joint geometric and dynamical approach.

With the inclusion of the Square Kilometre Array (SKA), radio interferometric arrays such as SKA-VLBI will be capable of detecting fainter radio sources and, consequently, a larger population of compact binaries, including pulsar binaries \citep{Li+2024-SKA-VLBI, Lin+2026}. The combination of radio and optical astrometric observations, including data from Gaia and future observations with other astrometric facilities, will provide new opportunities to accurately determine the individual masses and complete orbital elements of compact binary systems.

\begin{acknowledgments}
This work was funded by the National
Key R\&D Program of China (grant No. 2024YFA1611504);
the NSFC grants 12403077, 12403041, 12503071, and
11933011; the Xinjiang Talent Development Fund (No. XJRC-2025-KJ-YJ-CXPT-180); the Quantum Science and Technology National Science and Technology Major Project (grant No. 2024ZD0300304); and the Key
Laboratory for Radio Astronomy. This work has made use of data from the European Space Agency (ESA) mission \emph{Gaia} (\url{www.cosmos.esa.int/gaia}), processed by the Gaia Data Processing and Analysis Consortium (DPAC, \url{www.cosmos.esa.int/web/gaia/dpac/consortium}). 
\end{acknowledgments}

\bibliography{sample701}{}

@article{GaiaDR4Astrometry,
       author = {{Hern{\'a}ndez}, J. and {Lindegren}, L. and {Klioner}, S. and {Bastian}, U. and {Bombrun}, A. and {Crowley}, C. and {Gerlach}, E. and {Ramos-Lerate}, M. and {Steidelm{\"u}ller}, H. and {Casta{\~n}eda}, J. and {Davidson}, M. and {Rowell}, N. and {de Torres}, A. and {Delgado}, A. and {Sahlmann}, J. and {Teyssier}, D. and {Hobbs}, D. and {Dolgakov}, I. and {Geyer}, R. and {Meichsner}, J. and {Torra}, F. and {Biermann}, M. and {Lammers}, U. and {Ortiz de Landaluce}, I. and {Gaillard}, N. and {Fabricius}, C. and {Portell}, J. and {Gracia-Abril}, G. and {Abbas}, U. and {Abreu Aramburu}, A. and {Akhmetov}, V.~S. and {Altmann}, M. and {Balaguer-N{\'u}{\~n}ez}, L. and {Balog}, Z. and {Barache}, C. and {Becciani}, U. and {Bernet}, M. and {Bertolotto}, C. and {Bertone}, S. and {Bianchi}, L. and {Bouquillon}, S. and {Brown}, A.~G.~A. and {Bucciarelli}, B. and {Busonero}, D. and {Butkevich}, A.~G. and {Buzzi}, R. and {Cabezas}, D. and {Cancelliere}, R. and {C{\'a}novas}, H. and {Carlucci}, T. and {Cesare}, V. and {Charlot}, P. and {Crosta}, M. and {Drimmel}, R. and {Esquej}, P. and {Fernandez Centeno}, A. and {Fern{\'a}ndez-Hern{\'a}ndez}, J. and {Fienga}, A. and {Filipello}, L. and {Fraile Garcia}, E. and {Gai}, M. and {Garralda Torres}, N. and {Guerra}, R. and {Guti{\'e}rrez-S{\'a}nchez}, R. and {Hambly}, N.~C. and {Hilger}, T. and {Hurtado Moreno}, J. and {Jordan}, S. and {Jorissen}, A. and {Lattanzi}, M.~G. and {Liao}, S. and {Licata}, E. and {Lister}, T.~A. and {L{\"o}ffler}, W. and {L{\'o}pez-Miralles}, J. and {Manche}, H. and {Marchant}, J.~M. and {Mar{\'\i}n Pina}, D. and {Mart{\'\i}n-Fleitas}, J.~M. and {Masip}, A. and {McMillan}, P.~J. and {Mignard}, F. and {Mints}, A. and {Molina}, D. and {Montero}, A. and {Mora}, A. and {Morbidelli}, R. and {Mudimadugula}, R. and {Nu{\~n}ez Campos}, M. and {Pagani}, C. and {Panuzzo}, P. and {del Peloso}, E.~F. and {Perina}, S. and {Poggio}, E. and {Prusti}, T. and {Re Fiorentin}, P. and {Riva}, A. and {Sagrist{\`a} Sell{\'e}s}, A. and {Sanchez Gimenez}, V. and {Sarasso}, M. and {Sciacca}, E. and {Serpell}, E. and {Smart}, R.~L. and {Souami}, D. and {Spagna}, A. and {Steele}, I.~A. and {Stuhlinger}, M. and {Taris}, F. and {Utrilla}, E. and {Vecchiato}, A. and {Villar}, E. and {Weingrill}, K.},
        title = "{Gaia Data Release 4: The astrometric solution}",
      journal = {arXiv e-prints},
         year = 2026,
        month = dec,
          eid = {arXiv:2612.03167},
        pages = {arXiv:2612.03167},
archivePrefix = {arXiv},
       eprint = {2612.03167},
 primaryClass = {astro-ph.GA},
       adsurl = {https://scixplorer.org/abs/2026arXiv261203167H}
}

@article{GaiaDR4Content,
  author = {{Gaia Collaboration} and {Brown}, A.~G.~A. and {Vallenari}, A. and {Sahlmann}, J. and others},
  title = "{Gaia Data Release 4. Content and Properties}",
  journal = {\aap},
  year = 2026,
  month = dec,
  eid = {arXiv:2612.06191},
  pages = {arXiv:2612.06191},
  archivePrefix = {arXiv},
  eprint = {2612.06191},
  primaryClass = {astro-ph.IM},
  doi = {10.48550/arXiv.2612.06191},
  adsurl = {https://scixplorer.org/abs/arXiv:2612.06191/abstract}
}

@ARTICLE{Negueruela+2011,
       author = {{Negueruela}, Ignacio and {Rib{\'o}}, Marc and {Herrero}, Artemio and {Lorenzo}, Javier and {Khangulyan}, Dmitry and {Aharonian}, Felix A.},
        title = "{Astrophysical Parameters of LS 2883 and Implications for the PSR B1259-63 Gamma-ray Binary}",
      journal = {\apjl},
         year = 2011,
        month = may,
       volume = {732},
       number = {1},
          eid = {L11},
        pages = {L11},
          doi = {10.1088/2041-8205/732/1/L11},
archivePrefix = {arXiv},
       eprint = {1103.4636},
 primaryClass = {astro-ph.HE},
       adsurl = {https://scixplorer.org/abs/2011ApJ...732L..11N}
}

@ARTICLE{Shannon+2014,
       author = {{Shannon}, R.~M. and {Johnston}, S. and {Manchester}, R.~N.},
        title = "{The kinematics and orbital dynamics of the PSR B1259-63/LS 2883 system from 23 yr of pulsar timing}",
      journal = {\mnras},
         year = 2014,
        month = feb,
       volume = {437},
       number = {4},
        pages = {3255-3264},
          doi = {10.1093/mnras/stt2123},
archivePrefix = {arXiv},
       eprint = {1311.0588},
 primaryClass = {astro-ph.SR},
       adsurl = {https://scixplorer.org/abs/2014MNRAS.437.3255S}
}

@ARTICLE{GaiaNS2026,
       author = {{El-Badry}, Kareem and {Latham}, David W. and {Rix}, Hans-Walter and {Bieryla}, Allyson and {Buchhave}, Lars A. and {Shahaf}, Sahar and {Mazeh}, Tsevi and {M{\"u}ller-Horn}, Johanna and {Nagarajan}, Pranav and {Yamaguchi}, Natsuko and et al.},
        title = "{Spectroscopic follow-up of compact object binary candidates from Gaia DR3: White dwarfs, neutron stars, black holes, and the parallax zeropoint}",
      journal = {The Open Journal of Astrophysics},
         year = 2026,
        month = oct,
       volume = {9},
        pages = {72274},
          doi = {10.33232/001c.172274},
archivePrefix = {arXiv},
       eprint = {2608.06453},
 primaryClass = {astro-ph.SR},
       adsurl = {https://scixplorer.org/abs/2026OJAp....972274E}
}

@article{GaiaDR4BH,
       author = {{Gaia Collaboration} and {Mazeh}, T. and {Panuzzo}, P. and {Holl}, B. and {El-Badry}, K. and {Babusiaux}, C. and {Bastian}, U. and {Binnenfeld}, A. and {Eyer}, L. and {Jorissen}, A. and et al.},
        title = "{Gaia Data Release 4: Dormant black holes discovered in binaries}",
      journal = {arXiv e-prints},
         year = 2026,
        month = dec,
          eid = {arXiv:2612.04279},
        pages = {arXiv:2612.04279},
archivePrefix = {arXiv},
       eprint = {2612.04279},
 primaryClass = {astro-ph.SR},
       adsurl = {https://scixplorer.org/abs/2026arXiv261204279G}
}

@ARTICLE{Dubus2006,
       author = {{Dubus}, G.},
        title = "{Gamma-ray binaries: pulsars in disguise?}",
      journal = {\aap},
         year = 2006,
        month = sep,
       volume = {456},
       number = {3},
        pages = {801-817},
          doi = {10.1051/0004-6361:20054779},
archivePrefix = {arXiv},
       eprint = {astro-ph/0605287},
 primaryClass = {astro-ph},
       adsurl = {https://scixplorer.org/abs/2006A&A...456..801D}
}

@ARTICLE{Chernyakova+2009,
       author = {{Chernyakova}, M. and {Neronov}, A. and {Aharonian}, F. and {Uchiyama}, Y. and {Takahashi}, T.},
        title = "{X-ray observations of PSR B1259-63 near the 2007 periastron passage}",
      journal = {\mnras},
         year = 2009,
        month = aug,
       volume = {397},
       number = {4},
        pages = {2123-2132},
          doi = {10.1111/j.1365-2966.2009.15116.x},
       adsurl = {https://scixplorer.org/abs/2009MNRAS.397.2123C}
}

@ARTICLE{Bosch-Ramon+2006,
       author = {{Bosch-Ramon}, V. and {Romero}, G.~E. and {Paredes}, J.~M.},
        title = "{A broadband leptonic model for gamma-ray emitting microquasars}",
      journal = {\aap},
         year = 2006,
        month = feb,
       volume = {447},
       number = {1},
        pages = {263-276},
          doi = {10.1051/0004-6361:20053633},
archivePrefix = {arXiv},
       eprint = {astro-ph/0509086},
 primaryClass = {astro-ph},
       adsurl = {https://scixplorer.org/abs/2006A&A...447..263B}
}

@ARTICLE{Tavani+1997,
       author = {{Tavani}, Marco and {Arons}, Jonathan},
        title = "{Theory of High-Energy Emission from the Pulsar/Be Star System PSR 1259-63. I. Radiation Mechanisms and Interaction Geometry}",
      journal = {\apj},
         year = 1997,
        month = mar,
       volume = {477},
       number = {1},
        pages = {439-464},
          doi = {10.1086/303676},
archivePrefix = {arXiv},
       eprint = {astro-ph/9609086},
 primaryClass = {astro-ph},
       adsurl = {https://scixplorer.org/abs/1997ApJ...477..439T}
}

@ARTICLE{Dubus2013,
       author = {{Dubus}, Guillaume},
        title = "{Gamma-ray binaries and related systems}",
      journal = {\aapr},
         year = 2013,
        month = aug,
       volume = {21},
          eid = {64},
        pages = {64},
          doi = {10.1007/s00159-013-0064-5},
archivePrefix = {arXiv},
       eprint = {1307.7083},
 primaryClass = {astro-ph.HE},
       adsurl = {https://ui.adsabs.harvard.edu/abs/2013A&ARv..21...64D}
}

@ARTICLE{van-Soelen+2024,
       author = {{van Soelen}, B. and {Bordas}, P. and {Negueruela}, I. and {de O{\~n}a Wilhelmi}, E. and {Papitto}, A. and {Rib{\'o}}, M.},
        title = "{NIR spectral classification of the companion in the gamma-ray binary HESS J1832-093 as an O6 V star}",
      journal = {\mnras},
         year = 2024,
        month = mar,
       volume = {529},
       number = {1},
        pages = {L102-L107},
          doi = {10.1093/mnrasl/slae007},
archivePrefix = {arXiv},
       eprint = {2401.05838},
 primaryClass = {astro-ph.HE},
       adsurl = {https://ui.adsabs.harvard.edu/abs/2024MNRAS.529L.102V}
}

@ARTICLE{Fan+2024,
       author = {{Fan}, Yi-Zhong and {Han}, Ming-Zhe and {Jiang}, Jin-Liang and {Shao}, Dong-Sheng and {Tang}, Shao-Peng},
        title = "{Maximum gravitational mass MTOV=2.25-0.07+0.08M{\ensuremath{\odot}} inferred at about 3\% precision with multimessenger data of neutron stars}",
      journal = {\prd},
         year = 2024,
        month = feb,
       volume = {109},
       number = {4},
          eid = {043052},
        pages = {043052},
          doi = {10.1103/PhysRevD.109.043052},
archivePrefix = {arXiv},
       eprint = {2309.12644},
 primaryClass = {astro-ph.HE},
       adsurl = {https://scixplorer.org/abs/2024PhRvD.109d3052F}
}

@ARTICLE{Molla+2017,
       author = {{Molla}, Aslam Ali and {Chakrabarti}, Sandip K. and {Debnath}, Dipak and {Mondal}, Santanu},
        title = "{Estimation of Mass of Compact Object in H 1743-322 from 2010 and 2011 Outbursts using TCAF Solution and Spectral Index-QPO Frequency Correlation}",
      journal = {\apj},
         year = 2017,
        month = jan,
       volume = {834},
       number = {1},
          eid = {88},
        pages = {88},
          doi = {10.3847/1538-4357/834/1/88},
archivePrefix = {arXiv},
       eprint = {1611.01266},
 primaryClass = {astro-ph.HE},
       adsurl = {https://scixplorer.org/abs/2017ApJ...834...88M}
}

@ARTICLE{Ozel-Freire2016,
       author = {{{\"O}zel}, Feryal and {Freire}, Paulo},
        title = "{Masses, Radii, and the Equation of State of Neutron Stars}",
      journal = {\araa},
         year = 2016,
        month = sep,
       volume = {54},
        pages = {401-440},
          doi = {10.1146/annurev-astro-081915-023322},
archivePrefix = {arXiv},
       eprint = {1603.02698},
 primaryClass = {astro-ph.HE},
       adsurl = {https://scixplorer.org/abs/2016ARA&A..54..401O}
}

@INCOLLECTION{van-der-Klis2006,
       author = {{van der Klis}, M.},
        title = "{Rapid X-ray Variability}",
    booktitle = {Compact stellar X-ray sources},
         year = 2006,
       editor = {{Lewin}, Walter H.~G. and {van der Klis}, Michiel},
       volume = {39},
        pages = {39-112},
       adsurl = {https://scixplorer.org/abs/2006csxs.book...39V}
}

@ARTICLE{Kramer+2006,
       author = {{Kramer}, M. and {Stairs}, I.~H. and {Manchester}, R.~N. and {McLaughlin}, M.~A. and {Lyne}, A.~G. and {Ferdman}, R.~D. and {Burgay}, M. and {Lorimer}, D.~R. and {Possenti}, A. and {D'Amico}, N. and {Sarkissian}, J.~M. and {Hobbs}, G.~B. and {Reynolds}, J.~E. and {Freire}, P.~C.~C. and {Camilo}, F.},
        title = "{Tests of General Relativity from Timing the Double Pulsar}",
      journal = {Science},
         year = 2006,
        month = oct,
       volume = {314},
       number = {5796},
        pages = {97-102},
          doi = {10.1126/science.1132305},
archivePrefix = {arXiv},
       eprint = {astro-ph/0609417},
 primaryClass = {astro-ph},
       adsurl = {https://ui.adsabs.harvard.edu/abs/2006Sci...314...97K}
}

@ARTICLE{Jayasinghe+2021,
       author = {{Jayasinghe}, T. and {Stanek}, K.~Z. and {Thompson}, Todd A. and {Kochanek}, C.~S. and {Rowan}, D.~M. and {Vallely}, P.~J. and {Strassmeier}, K.~G. and {Weber}, M. and {Hinkle}, J.~T. and {Hambsch}, F. -J. and {Martin}, D.~V. and {Prieto}, J.~L. and {Pessi}, T. and {Huber}, D. and {Auchettl}, K. and {Lopez}, L.~A. and {Ilyin}, I. and {Badenes}, C. and {Howard}, A.~W. and {Isaacson}, H. and {Murphy}, S.~J.},
        title = "{A unicorn in monoceros: the 3 M$_{{\ensuremath{\odot}}}$ dark companion to the bright, nearby red giant V723 Mon is a non-interacting, mass-gap black hole candidate}",
      journal = {\mnras},
         year = 2021,
        month = jun,
       volume = {504},
       number = {2},
        pages = {2577-2602},
          doi = {10.1093/mnras/stab907},
archivePrefix = {arXiv},
       eprint = {2101.02212},
 primaryClass = {astro-ph.SR},
       adsurl = {https://ui.adsabs.harvard.edu/abs/2021MNRAS.504.2577J}
}

@ARTICLE{Abbott+2023,
       author = {{Abbott}, R. and {Abbott}, T.~D. and {Acernese}, F. and {Ackley}, K. and {Adams}, C. and {Adhikari}, N. and {Adhikari}, R.~X. and {Adya}, V.~B. and {Affeldt}, C. and {Agarwal}, D. and et al.},
        title = "{GWTC-3: Compact Binary Coalescences Observed by LIGO and Virgo during the Second Part of the Third Observing Run}",
      journal = {Physical Review X},
         year = 2023,
        month = oct,
       volume = {13},
       number = {4},
          eid = {041039},
        pages = {041039},
          doi = {10.1103/PhysRevX.13.041039},
archivePrefix = {arXiv},
       eprint = {2111.03606},
 primaryClass = {gr-qc},
       adsurl = {https://ui.adsabs.harvard.edu/abs/2023PhRvX..13d1039A}
}

@ARTICLE{Miller-Jones+2021,
       author = {{Miller-Jones}, James C.~A. and {Bahramian}, Arash and {Orosz}, Jerome A. and {Mandel}, Ilya and {Gou}, Lijun and {Maccarone}, Thomas J. and {Neijssel}, Coenraad J. and {Zhao}, Xueshan and {Zi{\'o}{\l}kowski}, Janusz and {Reid}, Mark J. and {Uttley}, Phil and {Zheng}, Xueying and {Byun}, Do-Young and {Dodson}, Richard and {Grinberg}, Victoria and {Jung}, Taehyun and {Kim}, Jeong-Sook and {Marcote}, Benito and {Markoff}, Sera and {Rioja}, Mar{\'\i}a J. and {Rushton}, Anthony P. and {Russell}, David M. and {Sivakoff}, Gregory R. and {Tetarenko}, Alexandra J. and {Tudose}, Valeriu and {Wilms}, Joern},
        title = "{Cygnus X-1 contains a 21-solar mass black hole{\textemdash}Implications for massive star winds}",
      journal = {Science},
         year = 2021,
        month = mar,
       volume = {371},
       number = {6533},
        pages = {1046-1049},
          doi = {10.1126/science.abb3363},
archivePrefix = {arXiv},
       eprint = {2102.09091},
 primaryClass = {astro-ph.HE},
       adsurl = {https://ui.adsabs.harvard.edu/abs/2021Sci...371.1046M}
}

@ARTICLE{GaiaBH3+2024,
       author = {{Gaia Collaboration} and {Panuzzo}, P. and {Mazeh}, T. and {Arenou}, F. and {Holl}, B. and {Caffau}, E. and {Jorissen}, A. and {Babusiaux}, C. and {Gavras}, P. and {Sahlmann}, J. and {Bastian}, U. and {Wyrzykowski}, {\L}. and {Eyer}, L. and {Leclerc}, N. and {Bauchet}, N. and {Bombrun}, A. and {Mowlavi}, N. and {Seabroke}, G.~M. and {Teyssier}, D. and {Balbinot}, E. and {Helmi}, A. and {Brown}, A.~G.~A. and {Vallenari}, A. and {Prusti}, T. and {de Bruijne}, J.~H.~J. and {Barbier}, A. and {Biermann}, M. and {Creevey}, O.~L. and {Ducourant}, C. and {Evans}, D.~W. and {Guerra}, R. and {Hutton}, A. and {Jordi}, C. and {Klioner}, S.~A. and {Lammers}, U. and {Lindegren}, L. and {Luri}, X. and {Mignard}, F. and {Nicolas}, C. and {Randich}, S. and {Sartoretti}, P. and {Smiljanic}, R. and {Tanga}, P. and {Walton}, N.~A. and {Aerts}, C. and {Bailer-Jones}, C.~A.~L. and {Cropper}, M. and {Drimmel}, R. and {Jansen}, F. and {Katz}, D. and {Lattanzi}, M.~G. and {Soubiran}, C. and {Th{\'e}venin}, F. and {van Leeuwen}, F. and {Andrae}, R. and {Audard}, M. and {Bakker}, J. and {Blomme}, R. and {Casta{\~n}eda}, J. and {De Angeli}, F. and {Fabricius}, C. and {Fouesneau}, M. and {Fr{\'e}mat}, Y. and {Galluccio}, L. and {Guerrier}, A. and {Heiter}, U. and {Masana}, E. and {Messineo}, R. and {Nienartowicz}, K. and {Pailler}, F. and {Riclet}, F. and {Roux}, W. and {Sordo}, R. and {Gracia-Abril}, G. and {Portell}, J. and {Altmann}, M. and {Benson}, K. and {Berthier}, J. and {Burgess}, P.~W. and {Busonero}, D. and {Busso}, G. and {Cacciari}, C. and {C{\'a}novas}, H. and {Carrasco}, J.~M. and {Carry}, B. and {Cellino}, A. and {Cheek}, N. and {Clementini}, G. and {Damerdji}, Y. and {Davidson}, M. and {de Teodoro}, P. and {Delchambre}, L. and {Dell'Oro}, A. and {Fraile Garcia}, E. and {Garabato}, D. and {Garc{\'\i}a-Lario}, P. and {Haigron}, R. and {Hambly}, N.~C. and {Harrison}, D.~L. and {Hatzidimitriou}, D. and {Hern{\'a}ndez}, J. and {Hestroffer}, D. and {Hodgkin}, S.~T. and {Jamal}, S. and {Jevardat de Fombelle}, G. and {Jordan}, S. and {Krone-Martins}, A. and {Lanzafame}, A.~C. and {L{\"o}ffler}, W. and {Lorca}, A. and {Marchal}, O. and {Marrese}, P.~M. and {Moitinho}, A. and {Muinonen}, K. and {Nu{\~n}ez Campos}, M. and {Oreshina-Slezak}, I. and {Osborne}, P. and {Pancino}, E. and {Pauwels}, T. and {Recio-Blanco}, A. and {Riello}, M. and {Rimoldini}, L. and {Robin}, A.~C. and {Roegiers}, T. and {Sarro}, L.~M. and {Schultheis}, M. and {Smith}, M. and {Sozzetti}, A. and {Utrilla}, E. and {van Leeuwen}, M. and {Weingrill}, K. and {Abbas}, U. and {{\'A}brah{\'a}m}, P. and {Abreu Aramburu}, A. and {Ahmed}, S. and {Altavilla}, G. and {{\'A}lvarez}, M.~A. and {Anders}, F. and {Anderson}, R.~I. and {Anglada Varela}, E. and {Antoja}, T. and {Baig}, S. and {Baines}, D. and {Baker}, S.~G. and {Balaguer-N{\'u}{\~n}ez}, L. and {Balog}, Z. and {Barache}, C. and {Barros}, M. and {Barstow}, M.~A. and {Bartolom{\'e}}, S. and {Bashi}, D. and {Bassilana}, J.-L. and {Baudeau}, N. and {Becciani}, U. and {Bedin}, L.~R. and {Bellas-Velidis}, I. and {Bellazzini}, M. and {Beordo}, W. and {Bernet}, M. and {Bertolotto}, C. and {Bertone}, S. and {Bianchi}, L. and {Binnenfeld}, A. and {Blanco-Cuaresma}, S. and {Bland-Hawthorn}, J. and {Blazere}, A. and {Boch}, T. and {Bossini}, D. and {Bouquillon}, S. and {Bragaglia}, A. and {Braine}, J. and {Bratsolis}, E. and {Breedt}, E. and {Bressan}, A. and {Brouillet}, N. and {Brugaletta}, E. and {Bucciarelli}, B. and {Butkevich}, A.~G. and {Buzzi}, R. and {Camut}, A. and {Cancelliere}, R. and {Cantat-Gaudin}, T. and {Capilla Guilarte}, D. and {Carballo}, R. and {Carlucci}, T. and {Carnerero}, M.~I. and {Carretero}, J. and {Carton}, S. and {Casamiquela}, L. and {Casey}, A. and {Castellani}, M. and {Castro-Ginard}, A. and {Ceraj}, L. and {Cesare}, V. and {Charlot}, P. and {Chaudet}, C. and {Chemin}, L. and {Chiavassa}, A. and {Chornay}, N. and {Chosson}, D.},
        title = "{Discovery of a dormant 33 solar-mass black hole in pre-release Gaia astrometry}",
      journal = {\aap},
         year = 2024,
        month = jun,
       volume = {686},
          eid = {L2},
        pages = {L2},
          doi = {10.1051/0004-6361/202449763},
archivePrefix = {arXiv},
       eprint = {2404.10486},
 primaryClass = {astro-ph.GA},
       adsurl = {https://ui.adsabs.harvard.edu/abs/2024A&A...686L...2G}
}

@ARTICLE{GaiaBH2+2023,
       author = {{El-Badry}, Kareem and {Rix}, Hans-Walter and {Cendes}, Yvette and {Rodriguez}, Antonio C. and {Conroy}, Charlie and {Quataert}, Eliot and {Hawkins}, Keith and {Zari}, Eleonora and {Hobson}, Melissa and {Breivik}, Katelyn and {Rau}, Arne and {Berger}, Edo and {Shahaf}, Sahar and {Seeburger}, Rhys and {Burdge}, Kevin B. and {Latham}, David W. and {Buchhave}, Lars A. and {Bieryla}, Allyson and {Bashi}, Dolev and {Mazeh}, Tsevi and {Faigler}, Simchon},
        title = "{A red giant orbiting a black hole}",
      journal = {\mnras},
         year = 2023,
        month = may,
       volume = {521},
       number = {3},
        pages = {4323-4348},
          doi = {10.1093/mnras/stad799},
archivePrefix = {arXiv},
       eprint = {2302.07880},
 primaryClass = {astro-ph.SR},
       adsurl = {https://ui.adsabs.harvard.edu/abs/2023MNRAS.521.4323E}
}

@ARTICLE{GaiaBH1+2023,
       author = {{El-Badry}, Kareem and {Rix}, Hans-Walter and {Quataert}, Eliot and {Howard}, Andrew W. and {Isaacson}, Howard and {Fuller}, Jim and {Hawkins}, Keith and {Breivik}, Katelyn and {Wong}, Kaze W.~K. and {Rodriguez}, Antonio C. and {Conroy}, Charlie and {Shahaf}, Sahar and {Mazeh}, Tsevi and {Arenou}, Fr{\'e}d{\'e}ric and {Burdge}, Kevin B. and {Bashi}, Dolev and {Faigler}, Simchon and {Weisz}, Daniel R. and {Seeburger}, Rhys and {Almada Monter}, Silvia and {Wojno}, Jennifer},
        title = "{A Sun-like star orbiting a black hole}",
      journal = {\mnras},
         year = 2023,
        month = jan,
       volume = {518},
       number = {1},
        pages = {1057-1085},
          doi = {10.1093/mnras/stac3140},
archivePrefix = {arXiv},
       eprint = {2209.06833},
 primaryClass = {astro-ph.SR},
       adsurl = {https://ui.adsabs.harvard.edu/abs/2023MNRAS.518.1057E}
}

@ARTICLE{GaiaNSothers+2024,
       author = {{El-Badry}, Kareem and {Rix}, Hans-Walter and {Latham}, David W. and {Shahaf}, Sahar and {Mazeh}, Tsevi and {Bieryla}, Allyson and {Buchhave}, Lars A. and {Andrae}, Ren{\'e} and {Yamaguchi}, Natsuko and {Isaacson}, Howard and {Howard}, Andrew W. and {Savino}, Alessandro and {Ilyin}, Ilya V.},
        title = "{A population of neutron star candidates in wide orbits from Gaia astrometry}",
      journal = {The Open Journal of Astrophysics},
         year = 2024,
        month = jul,
       volume = {7},
          eid = {58},
        pages = {58},
          doi = {10.33232/001c.121261},
archivePrefix = {arXiv},
       eprint = {2405.00089},
 primaryClass = {astro-ph.SR},
       adsurl = {https://ui.adsabs.harvard.edu/abs/2024OJAp....7E..58E}
}

@ARTICLE{Miller-Jones+2018,
       author = {{Miller-Jones}, J.~C.~A. and {Deller}, A.~T. and {Shannon}, R.~M. and {Dodson}, R. and {Mold{\'o}n}, J. and {Rib{\'o}}, M. and {Dubus}, G. and {Johnston}, S. and {Paredes}, J.~M. and {Ransom}, S.~M. and {Tomsick}, J.~A.},
        title = "{The geometric distance and binary orbit of PSR B1259-63}",
      journal = {\mnras},
         year = 2018,
        month = oct,
       volume = {479},
       number = {4},
        pages = {4849-4860},
          doi = {10.1093/mnras/sty1775},
archivePrefix = {arXiv},
       eprint = {1804.08402},
 primaryClass = {astro-ph.HE},
       adsurl = {https://ui.adsabs.harvard.edu/abs/2018MNRAS.479.4849M}
}

@ARTICLE{GaiaNS1+2024,
       author = {{El-Badry}, Kareem and {Simon}, Joshua D. and {Reggiani}, Henrique and {Rix}, Hans-Walter and {Latham}, David W. and {Bieryla}, Allyson and {Buchhave}, Lars A. and {Shahaf}, Sahar and {Mazeh}, Tsevi and {Chakrabarti}, Sukanya and {Guhathakurta}, Puragra and {Ilyin}, Ilya V. and {Tauris}, Thomas M.},
        title = "{A 1.9 solar-mass neutron star candidate in a 2-year orbit}",
      journal = {The Open Journal of Astrophysics},
         year = 2024,
        month = apr,
       volume = {7},
          eid = {27},
        pages = {27},
          doi = {10.33232/001c.116675},
archivePrefix = {arXiv},
       eprint = {2402.06722},
 primaryClass = {astro-ph.SR},
       adsurl = {https://ui.adsabs.harvard.edu/abs/2024OJAp....7E..27E}
}

@INCOLLECTION{Lin+2026,
       author = {{Lin}, Zehao and {Li}, Yingjie and {Hao}, Chaojie and {Li}, Jingjing and {Dong}, Yiwei and {liu}, Dejian and {Xu}, Ye},
        title = "{Compact Objects Revealed by SKA and SKA-VLBI}",
    booktitle = {Advancing Astrophysics with the SKA - II},
         year = 2026,
       editor = {{Bonaldi}, Anna and {Bourke}, Tyler L. and {Hartley}, Philippa and {An}, Tao and {Audard}, Marc and {Bayandina}, Olga and {Bellomo}, Nicola and {Bianchi}, Eleonora and {Burgay}, Marta and {Callingham}, Joseph and {Camera}, Stefano and {Casasola}, Viviana and {Cuciti}, Virginia and {Cole}, Philippa and {Gupta}, Neeraj and {Hale}, Catherine L. and {Harrison}, Ian and {Hessels}, Jason and {Huege}, Tim and {Joshi}, Bhal Chandra and {Karastergiou}, Aris and {Liu}, Adrian and {Miller-Jones}, James and {Mao}, S.~A. and {Moldon}, Javier and {Morabito}, Leah K. and {Mulrey}, Katharine and {O'Sullivan}, Shane and {Oberoi}, Divya and {Pisano}, D.~J. and {Rajwade}, Kaustubh and {Sargent}, Mark T. and {Sharma}, Rohit and {Spinelli}, Marta and {Sun}, Xiaohui and {Tabatabaei}, Fatemeh and {Trott}, Cathryn and {van Loon}, Jacco Th. and {Vernstrom}, Tessa and {Lal}, Dharam and {Wagg}, Jeff and {Wang}, Jing and {Wang}, Ke and {Wedemeyer}, Sven and {West}, Jennifer and {Woudt}, Patrick and {Yang}, Jun and {Zucca}, Pietro},
          eid = {161},
        pages = {161},
          doi = {10.48550/arXiv.2606.25543},
       adsurl = {https://scixplorer.org/abs/2026aask.bookE.161L}
}

@ARTICLE{Foreman-Mackey+2013,
       author = {{Foreman-Mackey}, Daniel and {Hogg}, David W. and {Lang}, Dustin and {Goodman}, Jonathan},
        title = "{emcee: The MCMC Hammer}",
      journal = {\pasp},
         year = 2013,
        month = mar,
       volume = {125},
       number = {925},
        pages = {306},
          doi = {10.1086/670067},
archivePrefix = {arXiv},
       eprint = {1202.3665},
 primaryClass = {astro-ph.IM},
       adsurl = {https://ui.adsabs.harvard.edu/abs/2013PASP..125..306F}
}
\bibliographystyle{aasjournalv7}

\end{document}